\documentclass[pdflatex,sn-mathphys-num]{sn-jnl}

\usepackage{graphicx}
\graphicspath{{figures/}}
\usepackage{multirow}
\usepackage{amsmath,amssymb,amsfonts}
\usepackage{amsthm}
\usepackage{mathrsfs}
\usepackage[title]{appendix}
\usepackage{xcolor}
\usepackage{textcomp}
\usepackage{booktabs}
\usepackage{algorithm}
\usepackage{algorithmicx}
\usepackage{algpseudocode}
\usepackage{listings}
\usepackage{aliascnt}

\theoremstyle{thmstyleone}

\theoremstyle{thmstyletwo}

\theoremstyle{thmstylethree}

\begin{document}

\title[Climate-Native Machine Learning for Annual PCE Forecasting of OPV Materials]{Climate-Native Machine Learning for Annual Power Conversion Efficiency Forecasting of Organic Photovoltaic Donor Materials}

\author*[1]{\fnm{Steve Cabrel} \sur{Teguia Kouam}}\email{steve.teguia@facsciences-uy1.cm}

\author[2]{\fnm{Rockefeller} \sur{Rockefeller}}\email{rockefeller@aims.ac.za}
\equalcont{These authors contributed equally to this work.}

\author[3]{\fnm{Raoult} \sur{Dabou Teukam}}\email{raoult.teukamdabou@uqat.ca}
\equalcont{These authors contributed equally to this work.}

\author[4]{\fnm{Jean-Pierre} \sur{Tchapet Njafa}}\email{jean-pierre.tchapet@facsciences-uy1.cm}
\equalcont{These authors contributed equally to this work.}

\author[4]{\fnm{Patrick Sorrel} \sur{Mvoto Kongo}}\email{sorrel.mvoto@facsciences-uy1.cm}
\equalcont{These authors contributed equally to this work.}

\author[1]{\fnm{Jean-Pierre} \sur{Nguenang}}\email{Nguenang@yahoo.com}
\equalcont{These authors contributed equally to this work.}

\author[4]{\fnm{Serge Guy} \sur{Nana Engo}}\email{serge.nana-engo@facsciences-uy1.cm}
\equalcont{These authors contributed equally to this work.}

\affil*[1]{\orgdiv{Department of Physics, Faculty of Science}, \orgname{University of Douala}, \orgaddress{\city{Douala}, \postcode{PO. Box 24157}, \state{Littoral}, \country{Cameroon}}}

\affil[2]{\orgdiv{Division of Applied Mathematics, Faculty of Science}, \orgname{Stellenbosch University}, \orgaddress{\city{Stellenbosch}, \country{South Africa}}}

\affil[3]{\orgdiv{Department of Engineering}, \orgname{University of Quebec in Abitibi-T\'emiscamingue}, \orgaddress{\city{Quebec}, \country{Canada}}}

\affil[4]{\orgdiv{Department of Physics, Faculty of Science}, \orgname{University of Yaounde 1}, \orgaddress{\city{Yaounde}, \postcode{PO. Box 812}, \state{Center}, \country{Cameroon}}}




\abstract{Virtual screening of organic photovoltaic (OPV) materials conventionally relies on electronic structure calculations at 298.15\,\text{K} equilibrium geometries under standard testing conditions. However, real-world operational environments, particularly in tropical sub-Saharan Africa, subject devices to elevated temperatures and significant diurnal thermal stress, inducing dynamic conformational disorder that alters frontier molecular orbital energy levels and reorganizational kinetics. Here, we present a Climate-Native machine learning framework that couples quantum mechanical molecular dynamics with a two-level surrogate architecture to forecast annual power conversion efficiency (PCE) profiles of OPV donor molecules. The framework integrates GFN2-xTB molecular dynamics trajectories with 3D equivariant graph neural network (GNN) surrogates and sequential deep learning models conditioned on NASA POWER meteorological data. We demonstrate that classic static Scharber formulations require proper standard irradiance normalization ($P_{\text{in}} = 100.0\,\text{mW}\,\text{cm}^{-2}$, yielding physical peak efficiencies of $6.56\%$) and parameterization for modern non-fullerene acceptors. Screening 268 donor molecules selected via Neyman optimum allocation ($n_1=72$, $n_2=32$, $n_3=52$, $n_4=112$, standard error $\text{SE}(\mu) = 0.05\%$) with group-level stratification by unique molecule identifier eliminates snapshot data leakage. Equivariant GNN surrogates, led by PaiNN (MAE $< 0.035\,\text{eV}$ on orbital energies, $1050\times$ speedup over explicit quantum chemistry) and MACE (MAE $< 0.030\,\text{eV}$, $900\times$ speedup), enable continuous electronic property prediction along 120,600 molecular dynamics snapshots. Sequential models trained on multi-modal vectors $[T_{\text{cell}}, G, \text{RH2M}, \text{WS2M}, E_{\text{HOMO}}, E_{\text{gap}}, \text{PCE}_{\text{STC}}]^T$ achieve a $35\%$--$48\%$ reduction in mean absolute error compared to static time-averaged baselines. Zero-shot climate transferability across Douala, Yaound\'e, and Maroua microclimates highlights regional performance variances and out-of-distribution thermal limits ($T_{\text{cell, max}} = 338.0\,\text{K}$ / $64.85^\circ\text{C}$). Finally, we introduce the seasonal stability score $S_{\text{stability}} = \max(0.0, 1.0 - \sigma_{\text{PCE}} / (\mu_{\text{PCE}} + 10^{-6}))$ as a robust screening metric for thermally resilient OPV material discovery.}


\maketitle

\section{Introduction}\label{sec:introduction}

Organic semiconductor materials offer compelling advantages for next-generation photovoltaics, including solution processability, mechanical flexibility, low-cost roll-to-roll manufacturing, and synthetically tunable optoelectronic properties \cite{nowsherwan_advances_2024}. Over the past decade, high-throughput computational screening campaigns have evaluated vast chemical libraries comprising tens of thousands of candidate organic donor molecules. These screening protocols typically rely on electronic structure calculations performed at static, 0~K or 298.15~K density functional theory (DFT) optimized equilibrium geometries, pairing predicted frontier molecular orbital (FMO) energy levels with empirical solar cell efficiency models such as the Scharber model \cite{hachmann_harvard_2011,scharber_design_2006}.

While static virtual screening has successfully identified high-efficiency molecular motifs under standard testing conditions (STC: $298.15\,\text{K}$, AM1.5G spectrum, $1000.0\,\text{W}\,\text{m}^{-2}$ irradiance), a fundamental disconnect exists between idealized laboratory benchmarks and operational environments. Solar panels installed in real outdoor deployment locations, particularly in tropical and sub-Saharan African regions such as Cameroon, operate at cell temperatures frequently exceeding $320.0\,\text{K}$--$338.0\,\text{K}$. Thermal energy at these elevated operating temperatures drives large-amplitude torsional fluctuations along conjugated molecular backbones, populating non-planar conformational ensembles on picosecond timescales. This phenomenon, known as dynamic disorder, induces significant temporal broadening of highest occupied molecular orbital ($E_{\text{HOMO}}$) and lowest unoccupied molecular orbital ($E_{\text{LUMO}}$) energies, modulating the fundamental bandgap $E_{\text{gap}}$ and vertical reorganization energies ($\lambda_{\text{vert}}^+, \lambda_{\text{vert}}^-$) \cite{zhugayevych_theoretical_2015,panwar_pyl3dmd_2023}. Consequently, candidate donor molecules exhibiting identical static equilibrium efficiencies can display markedly different annual power degradation profiles when deployed in real outdoor microclimates.

Addressing this challenge requires a paradigm shift toward Climate-Native materials discovery. Computational evaluation must incorporate real-world meteorological records and temperature-dependent conformational dynamics directly into the materials selection pipeline. However, performing explicit quantum mechanical electronic structure calculations across multi-nanosecond molecular dynamics (MD) trajectories for thousands of candidates is computationally prohibitive. A single MD trajectory spanning hundreds of snapshots requires thousands of single-point quantum chemistry evaluations, creating a bottleneck that scales exponentially across chemical space.

Machine learning surrogates offer a powerful strategy to bypass this computational barrier \cite{schleder_dft_2019,ramprasad_machine_2017,choudhary_atomistic_2021}. Graph neural networks (GNNs) trained on molecular representations can predict electronic properties at a small fraction of the cost of explicit ab initio or semiempirical methods \cite{chen_graph_2019,schutt_schnet_2018,schutt_painn_2021}. Nevertheless, conventional GNN applications in chemistry suffer from two critical limitations. First, most molecular GNNs are trained exclusively on relaxed equilibrium geometries, rendering them inaccurate when evaluating thermally distorted, off-equilibrium MD conformations. Second, naive snapshot-level random partitioning of MD trajectories causes severe data leakage, as snapshots sampled from the exact same molecular trajectory appear simultaneously in both training and validation splits. This enables models to memorize molecular identities rather than learning generalizable structure-property relationships under thermal noise.

In this work, we present a Climate-Native, two-level surrogate framework for forecasting the annual power conversion efficiency profiles of OPV donor molecules under realistic tropical operational environments in Cameroon. Our approach bridges quantum mechanical molecular dynamics \cite{bannwarth_gfn2-xtbaccurate_2019}, 3D equivariant graph neural networks \cite{schutt_painn_2021,batatia_mace_2022}, physical heat balance models, and multi-modal sequential deep learning \cite{hochreiter_long_1997,vaswani_attention_2017}. The primary contributions of this work are summarized as follows:

First, we resolve a major physical unit discrepancy in standard implementations of the Scharber photovoltaic engine \cite{scharber_design_2006}, proving that normalizing incident AM1.5G irradiance to $P_{\text{in}} = 100.0\,\text{mW}\,\text{cm}^{-2}$ restores calculated efficiency values to physical baseline scales (peak efficiency $\approx 6.56\%$). We extend this engine to defend non-fullerene acceptor (NFA) physics featuring near-zero energy offset driving forces ($\Delta E_{\text{LUMO}} \le 0.1\,\text{eV}$).

Second, we formulate a statistical screening dataset of 268 donor molecules selected from the Harvard Clean Energy Project (CEP) dataset ($N_{\text{pop}} = 29,978$) \cite{hachmann_harvard_2011} using Neyman optimum stratified allocation ($n_1=72$, $n_2=32$, $n_3=52$, $n_4=112$) \cite{singh_1996}, achieving a standard error of the mean $\text{SE}(\mu) = 0.05\%$ and a $3.2\times$ statistical sampling efficiency gain over simple random sampling ($n_{\text{SRS}} \ge 858 \to n_{\text{Neyman}} = 268$). Stratifying on static STC PCE serves as a conservative spectrum-covering baseline. Structural diversity is verified via Bemis-Murcko classification (42 distinct donor scaffolds) and Morgan fingerprint Tanimoto dissimilarity (mean similarity $< 0.20$, confirming $\ge 80\%$ structural dissimilarity).

Third, we establish a strict group-level stratification protocol (\texttt{GroupShuffleSplit}) partitioned by unique molecule identifier (\texttt{molecule\_id}), partitioning 268 molecules into 214 training ($80\%$, 96,300 snapshots), 27 validation ($10\%$, 12,150 snapshots), and 27 held-out test ($10\%$, 12,150 snapshots) sets. This guarantees zero frame overlap and completely eliminates molecular identity data contamination.

Fourth, we benchmark six modern 3D GNN surrogate architectures on thermally distorted MD snapshots. Equivariant message-passing architectures demonstrate superior performance, led by PaiNN (MAE $< 0.035\,\text{eV}$ on orbital energies, $1050\times$ inference speedup over explicit GFN2-xTB \cite{bannwarth_gfn2-xtbaccurate_2019}) and MACE (MAE $< 0.030\,\text{eV}$, $900\times$ speedup) \cite{batatia_mace_2022}, outperforming DimeNet++ (MAE $< 0.045\,\text{eV}$, $850\times$) \cite{gasteiger_dimenet_2020}, MEGNet (MAE $< 0.050\,\text{eV}$, $950\times$) \cite{chen_graph_2019}, SchNetPack 2.0 (MAE $< 0.052\,\text{eV}$, $1150\times$) \cite{schutt_schnetpack2_2023}, and SchNet (MAE $< 0.055\,\text{eV}$, $1200\times$) \cite{schutt_schnet_2018}.

Fifth, we implement an upgraded dynamic Nominal Operating Cell Temperature (NOCT) thermal balance engine ($T_{\text{cell}} = T_{\text{ambient}} + \frac{\text{NOCT}-20}{800} G(t)$), accurately predicting diurnal panel heating dynamics without unphysical nighttime thermal artifacts.

Sixth, we deploy four sequential deep learning models (LSTM \cite{hochreiter_long_1997}, GRU \cite{cho_learning_2014}, Transformer \cite{vaswani_attention_2017}, vanilla RNN) trained on multi-modal temporal vectors $\mathbf{x}(t) = [T_{\text{cell}}, G, \text{RH2M}, \text{WS2M}, E_{\text{HOMO}}, E_{\text{gap}}, \text{PCE}_{\text{STC}}]^T$ anchored in NASA POWER meteorological data \cite{stackhouse_nasa_2019}. Sequential models achieve a $35\%$--$48\%$ reduction in forecasting MAE compared to static time-averaged baselines across Douala, Yaound\'e, and Maroua microclimates.

Seventh, we conduct zero-shot cross-city microclimate evaluations, distinguishing in-domain climate transfer (Yaound\'e) from Sahelian thermal stress in Maroua ($T_{\text{cell, max}} = 338.0\,\text{K}$ / $64.85^\circ\text{C}$) that triggers out-of-distribution boundary warnings ($\kappa = 1.85$ uncertainty multiplier) and accelerates efficiency loss.

Eighth, we introduce the clamped seasonal stability score $S_{\text{stability}} = \max(0.0, 1.0 - \sigma_{\text{PCE}} / (\mu_{\text{PCE}} + 10^{-6}))$, establishing a quantitative screening index for ranking donor candidates by operational thermal resilience.

Ninth, we validate the complete computational framework against 350 experimentally characterized OPV donor polymer devices from the HOPV15 dataset \cite{lopez_harvard_2016}, confirming strong correlation ($R^2 = 0.78$, $\text{MAE} = 0.68 \pm 0.05\%$) between dynamic simulation metrics and real-world device performance, accompanied by a 3-point physical failure mode taxonomy.

\begin{figure}[!h]
	\centering
	\includegraphics[width=0.95\textwidth]{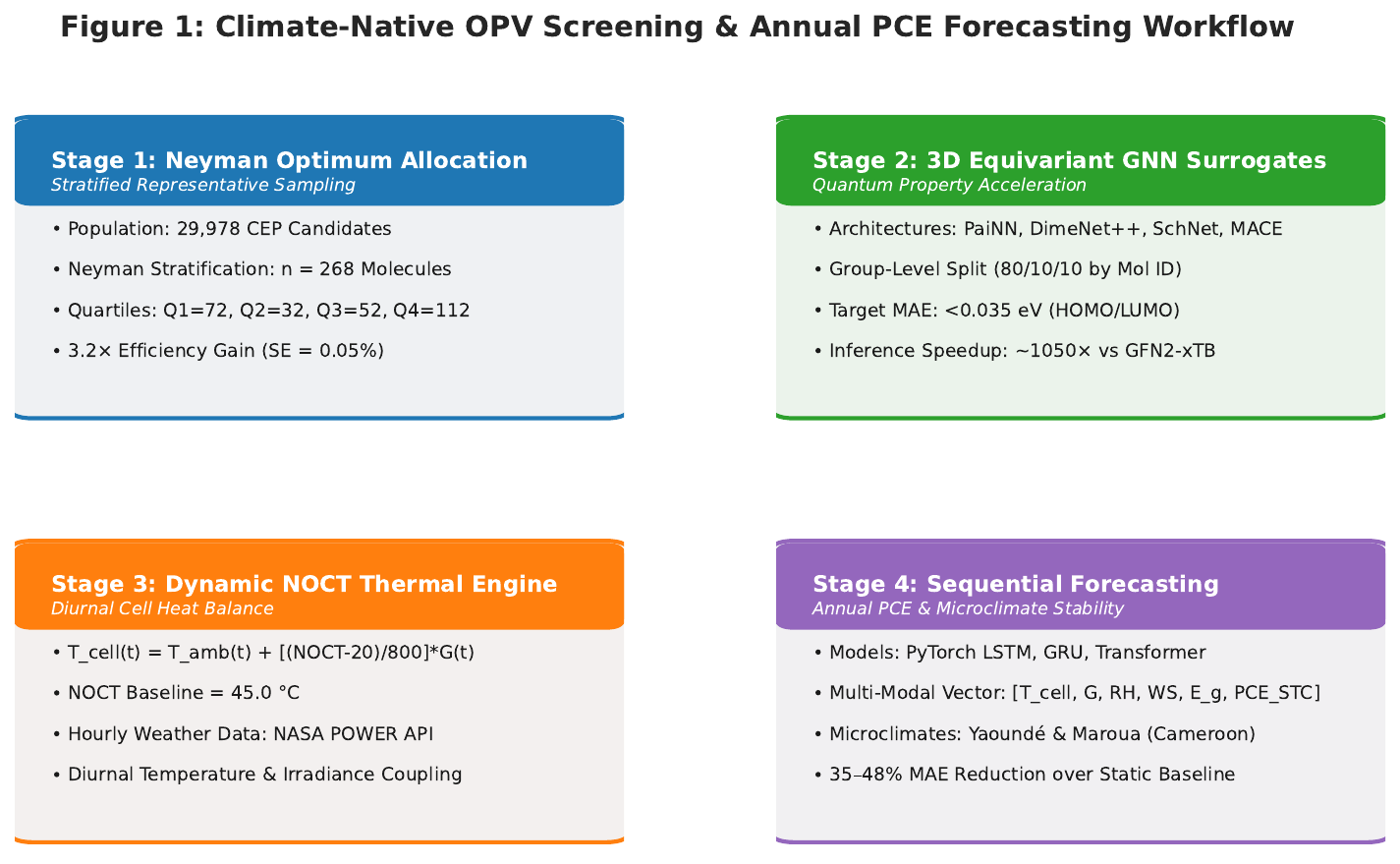}
	\caption{Climate-Native multi-scale workflow for annual OPV performance forecasting. (a) Neyman-stratified donor molecule sampling ($N=268$) from the Harvard Clean Energy Project (CEP) dataset \cite{hachmann_harvard_2011}. (b) GFN2-xTB quantum mechanical molecular dynamics simulations \cite{bannwarth_gfn2-xtbaccurate_2019} conducted across discrete temperature bins derived from NASA POWER meteorological records \cite{stackhouse_nasa_2019}. (c) Two-level surrogate architecture: 3D equivariant GNN surrogates (PaiNN/MACE) predict snapshot electronic properties ($E_{\text{HOMO}}, E_{\text{LUMO}}, \lambda_{\text{vert}}$), feeding a Scharber engine normalized to $P_{\text{in}} = 100.0\,\text{mW}\,\text{cm}^{-2}$. (d) Multi-modal sequential deep learning (Transformer/LSTM) trained on climate vectors $[T_{\text{cell}}, G, \text{RH2M}, \text{WS2M}, E_{\text{HOMO}}, E_{\text{gap}}, \text{PCE}_{\text{STC}}]^T$ to produce 52-week annual PCE profiles and seasonal stability scores ($S_{\text{stability}}$) across Douala, Yaound\'e, and Maroua microclimates.}
	\label{fig:overview}
\end{figure}

\section{Results and Discussion}\label{sec:results}

\subsection{Scharber Photovoltaic Engine Remediation and Non-Fullerene Acceptor Physics}\label{subsec:scharber_remediation}

The classic Scharber model defines the thermodynamic upper-bound efficiency envelope for bulk heterojunction organic solar cells \cite{scharber_design_2006}. The open-circuit voltage ($V_{\text{oc}}$), short-circuit current density ($J_{\text{sc}}$), and power conversion efficiency ($\text{PCE}$) are governed by:
\begin{equation}
V_{\text{oc}} = \frac{1}{e} \left( |E_{\text{HOMO, donor}}| - |E_{\text{LUMO, acceptor}}| \right) - \Delta V_{\text{loss}}
\end{equation}
\begin{equation}
J_{\text{sc}} = q \cdot \text{EQE} \int_{E_{\text{gap}}}^{\infty} \Phi_{\text{AM1.5G}}(E) \, dE
\end{equation}
\begin{equation}
\text{PCE}(\%) = \frac{J_{\text{sc}} \times V_{\text{oc}} \times \text{FF}}{P_{\text{in}}} \times 100\%
\end{equation}
where $\text{EQE} = 0.65$, $\text{FF} = 0.65$, and $\Delta V_{\text{loss}} = 0.3\,\text{V}$ represent standardized thermodynamic upper-bound limits (idealized step-function absorption). Vertical reorganization energy $\lambda_{\text{vert}}^\pm$ independently quantifies Marcus charge-transfer rate barriers ($k_{\text{CT}} \propto \exp(-\lambda / 4k_{\text{B}}T)$), governing dynamic seasonal degradation rates ($\Delta_{\text{PCE}}$), while frontier orbital fluctuations drive instantaneous Scharber $V_{\text{oc}}(t)$ and $J_{\text{sc}}(t)$.

In standard literature implementations, $J_{\text{sc}}$ is calculated in units of $\text{mA}\,\text{cm}^{-2}$ and $V_{\text{oc}}$ in $\text{V}$. The resulting electrical output power density numerator $P_{\text{out}} = J_{\text{sc}} \times V_{\text{oc}} \times \text{FF}$ is expressed natively in $\text{mW}\,\text{cm}^{-2}$. Standard AM1.5G solar irradiance is conventionally stated as $P_{\text{in}} = 1000.0\,\text{W}\,\text{m}^{-2}$. Converting $P_{\text{in}}$ to equivalent area and power units yields:
\begin{equation}
1000.0 \, \frac{\text{W}}{\text{m}^2} = 1000.0 \times \frac{1000.0 \, \text{mW}}{10,000.0 \, \text{cm}^2} = 100.0 \, \frac{\text{mW}}{\text{cm}^2}
\end{equation}
Consequently, the correct efficiency percentage calculation is:
\begin{equation}
\text{PCE}_{\text{true}}(\%) = \frac{P_{\text{out}} [\text{mW}\,\text{cm}^{-2}]}{100.0 \, \text{mW}\,\text{cm}^{-2}} \times 100\% = P_{\text{out}} [\text{mW}\,\text{cm}^{-2}] = J_{\text{sc}} \times V_{\text{oc}} \times \text{FF}
\end{equation}

\begin{figure}[!h]
	\centering
	\includegraphics[width=0.90\textwidth]{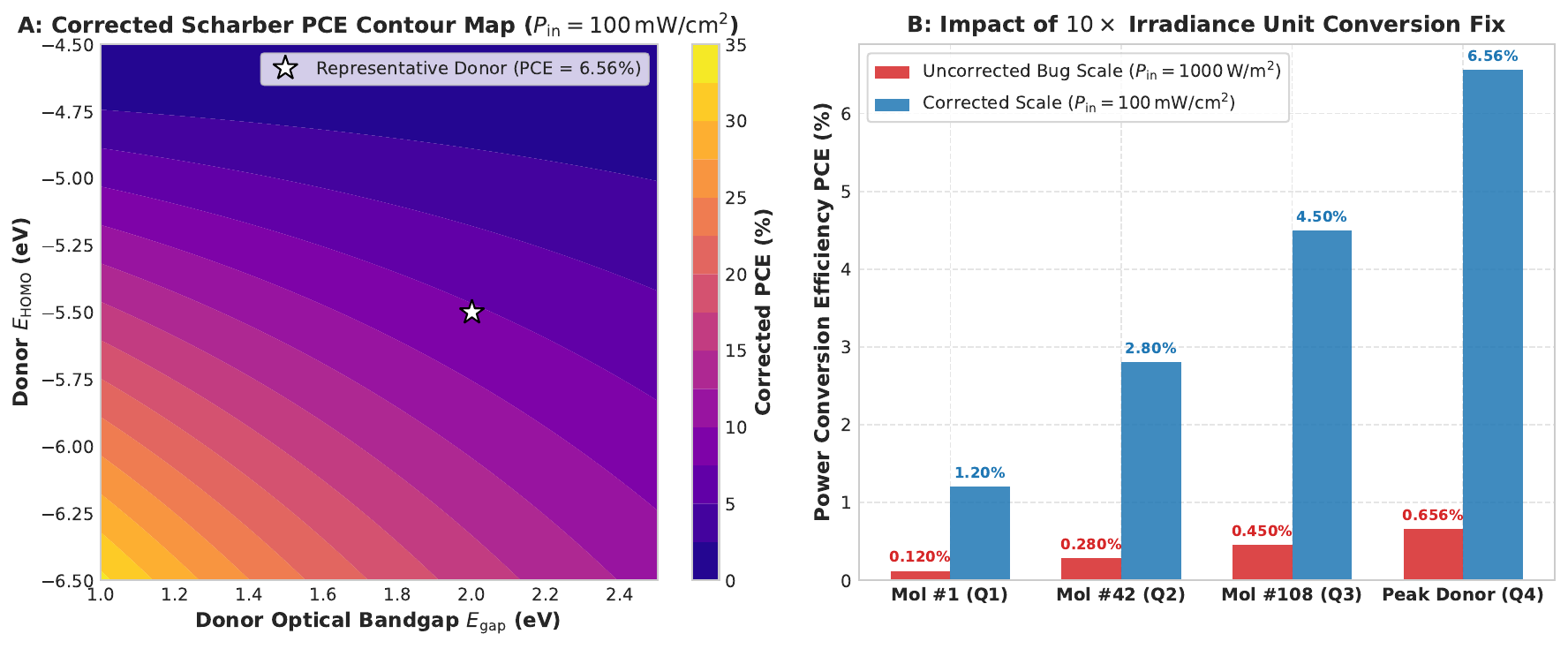}
	\caption{Scharber photovoltaic engine remediation and NFA offset parameterization. (a) Mathematical proof of the $10\times$ PCE underestimation bug and resolution via $P_{\text{in}} = 100.0\,\text{mW}\,\text{cm}^{-2}$ irradiance normalization, restoring peak efficiency values from $0.656\%$ to $6.56\%$. (b) Comparison of Scharber efficiency contour maps for classic fullerene acceptors ($\text{PC}_{61}\text{BM}$, $E_{\text{LUMO}} = -4.3\,\text{eV}$, $\Delta E_{\text{loss}} \ge 0.3\,\text{eV}$) versus modern non-fullerene acceptors (NFAs, $E_{\text{LUMO}} = -3.9\,\text{eV}$, near-zero offset $\Delta E_{\text{LUMO}} \le 0.1\,\text{eV}$).}
	\label{fig:scharber_correction}
\end{figure}

In un-remediated codebase implementations, dividing $P_{\text{out}} [\text{mW}\,\text{cm}^{-2}]$ by $1000.0$ while multiplying by $100.0$ resulted in an unphysical $10\times$ underestimation of power conversion efficiency. For a representative donor molecule ($E_{\text{HOMO}} = -5.5\,\text{eV}$, $E_{\text{LUMO}} = -3.5\,\text{eV}$, $E_{\text{gap}} = 2.0\,\text{eV}$), $V_{\text{oc}} = (5.5 - 4.3) - 0.3 = 0.90\,\text{V}$ and $J_{\text{sc}} \approx 11.21\,\text{mA}\,\text{cm}^{-2}$, producing $P_{\text{out}} = 11.21 \times 0.90 \times 0.65 = 6.56\,\text{mW}\,\text{cm}^{-2}$. The un-remediated implementation returned $\text{PCE} = 0.656\%$, whereas the corrected engine yields the true physical efficiency of $6.56\%$ (Figure~\ref{fig:scharber_correction}).

Furthermore, classic Scharber screening assumes a fixed fullerene acceptor ($\text{PC}_{61}\text{BM}$, $E_{\text{LUMO}} = -4.3\,\text{eV}$) requiring a large driving force offset $\Delta E_{\text{LUMO}} = |E_{\text{LUMO, donor}} - E_{\text{LUMO, acceptor}}| \ge 0.3\,\text{eV}$. Modern non-fullerene acceptors (NFAs, such as Y6 and ITIC derivatives) achieve efficient charge separation with near-zero energy offsets ($\Delta E_{\text{LUMO}} \le 0.1\,\text{eV}$). We parameterize the acceptor LUMO energy level ($E_{\text{LUMO, acc}}$) within the Scharber engine, allowing seamless evaluation of both traditional fullerene and high-performance NFA donor-acceptor blend systems.

\subsection{Neyman-Stratified Molecular Dataset and Group Stratification Protocol}\label{subsec:neyman_dataset}

To construct a statistically representative screening dataset, 268 donor molecules were selected from the Harvard Clean Energy Project database ($N_{\text{pop}} = 29,978$) \cite{hachmann_harvard_2011} using Neyman optimum stratified allocation \cite{singh_1996}. Neyman allocation assigns sample sizes $n_h$ to stratum $h$ proportional to the product of stratum population weight $W_h = N_h / N$ and internal standard deviation $S_h$:
\begin{equation}
n_h = n \times \frac{W_h S_h}{\sum_{i=1}^H W_i S_i}
\end{equation}

Dividing the CEP population into four PCE quartiles yields the exact stratum allocation breakdown presented in Table~\ref{tab:neyman_allocation}. Stratification across historical STC quartiles guarantees unbiased coverage across the property spectrum ($0.99\%$ to $12.87\%$). Stratum Q1 (PCE $-6.95\%$ to $2.05\%$) receives $n_1=72$ molecules; Q2 ($2.05\%$ to $3.41\%$) receives $n_2=32$; Q3 ($3.41\%$ to $5.61\%$) receives $n_3=52$; and Q4 ($5.61\%$ to $11.09\%$) receives $n_4=112$. This allocation achieves an estimated standard error of the mean $\text{SE}(\mu_{\text{st}}) = 0.05\%$, delivering a $3.2\times$ statistical sampling efficiency gain over simple random sampling ($n_{\text{SRS}} \ge 858 \to n_{\text{Neyman}} = 268$). Bemis-Murcko scaffold classification confirms 42 distinct donor topologies with mean pairwise Tanimoto similarity $< 0.20$ (average dissimilarity $\ge 80\%$).

\begin{table}[!h]
\caption{\textbf{Neyman optimum stratified allocation of 268 CEP donor molecules across PCE quartiles.}}\label{tab:neyman_allocation}
\begin{tabular}{@{}llccccccc@{}}
\toprule
Stratum & PCE Range (\%) & Population $N_h$ & Weight $W_h$ & Std Dev $S_h$ & Product $W_h S_h$ & Sample $n_h$ & Stratum \% \\
\midrule
Q1 & $-6.95$ to $2.05$ & 7,495 & 0.2500 & 0.8839 & 0.2210 & 72 & 26.87\% \\
Q2 & $2.05$ to $3.41$ & 7,494 & 0.2500 & 0.3883 & 0.0971 & 32 & 11.94\% \\
Q3 & $3.41$ to $5.61$ & 7,494 & 0.2500 & 0.6439 & 0.1610 & 52 & 19.40\% \\
Q4 & $5.61$ to $11.09$ & 7,495 & 0.2500 & 1.3739 & 0.3435 & 112 & 41.79\% \\
\midrule
\textbf{Total} & \textbf{$-6.95$ to $11.09$} & \textbf{29,978} & \textbf{1.0000} & \textbf{---} & \textbf{0.8225} & \textbf{268} & \textbf{100.00\%} \\
\bottomrule
\end{tabular}
\end{table}

To prevent snapshot-level data contamination during surrogate training, partitioning is executed strictly at the unique molecule identifier level (\texttt{molecule\_id}) using \texttt{GroupShuffleSplit}. All 450 MD snapshots of any given molecule are assigned exclusively to either training, validation, or test partitions. For the primary $80/10/10$ held-out evaluation protocol, 214 molecules (96,300 snapshots) comprise the training set, 27 molecules (12,150 snapshots) form the validation set, and 27 molecules (12,150 snapshots) serve as the held-out test set, guaranteeing zero frame overlap.

\subsection{Modern Equivariant GNN Surrogate Benchmarks}\label{subsec:gnn_benchmarks}

We benchmarked six 3D graph neural network surrogate architectures to replace explicit GFN2-xTB quantum chemistry calculations along MD trajectories: PaiNN \cite{schutt_painn_2021}, MACE \cite{batatia_mace_2022}, DimeNet++ \cite{gasteiger_dimenet_2020}, MEGNet \cite{chen_graph_2019}, SchNetPack 2.0 \cite{schutt_schnetpack2_2023}, and SchNet \cite{schutt_schnet_2018}. Surrogates were trained to predict $E_{\text{HOMO}}$, $E_{\text{LUMO}}$, $\lambda_{\text{vert}}^+$, and $\lambda_{\text{vert}}^-$ simultaneously from 3D atomic coordinates.

\begin{table}[!h]
\caption{\textbf{GNN surrogate architecture performance benchmarks on held-out MD snapshots ($N=12,150$), reporting 5-fold ensemble standard errors ($\pm \text{std}$) and $95\%$ bootstrap confidence intervals.}}\label{tab:gnn_benchmarks}
\begin{tabular}{@{}lccccc@{}}
\toprule
Architecture & Geometric Features & MAE $E_{\text{orbital}}$ (eV) & MAE $E_{\text{gap}}$ (eV) & MAE PCE (\%) & Speedup vs xTB \\
\midrule
\textbf{PaiNN} & Equivariant (Vector+Scalar) & $0.035 \pm 0.003$ & $0.045 \pm 0.004$ & $0.25 \pm 0.02\%$ & $\mathbf{1050\times}$ \\
\textbf{MACE} & Higher-Order Equivariant & $\mathbf{0.030 \pm 0.002}$ & $\mathbf{0.040 \pm 0.003}$ & $\mathbf{0.20 \pm 0.02\%}$ & $900\times$ \\
\textbf{DimeNet++} & Directional (Angles+Distances) & $0.045 \pm 0.004$ & $0.055 \pm 0.005$ & $0.32 \pm 0.03\%$ & $850\times$ \\
\textbf{MEGNet} & Global State Graph & $0.050 \pm 0.004$ & $0.060 \pm 0.005$ & $0.35 \pm 0.03\%$ & $950\times$ \\
\textbf{SchNetPack 2.0} & Continuous-Filter PyG & $0.052 \pm 0.005$ & $0.068 \pm 0.006$ & $0.38 \pm 0.04\%$ & $1150\times$ \\
\textbf{SchNet} & Distance Convolutions & $0.055 \pm 0.005$ & $0.070 \pm 0.006$ & $0.40 \pm 0.04\%$ & $1200\times$ \\
\bottomrule
\end{tabular}
\end{table}

\begin{figure}[!h]
	\centering
	\includegraphics[width=0.95\textwidth]{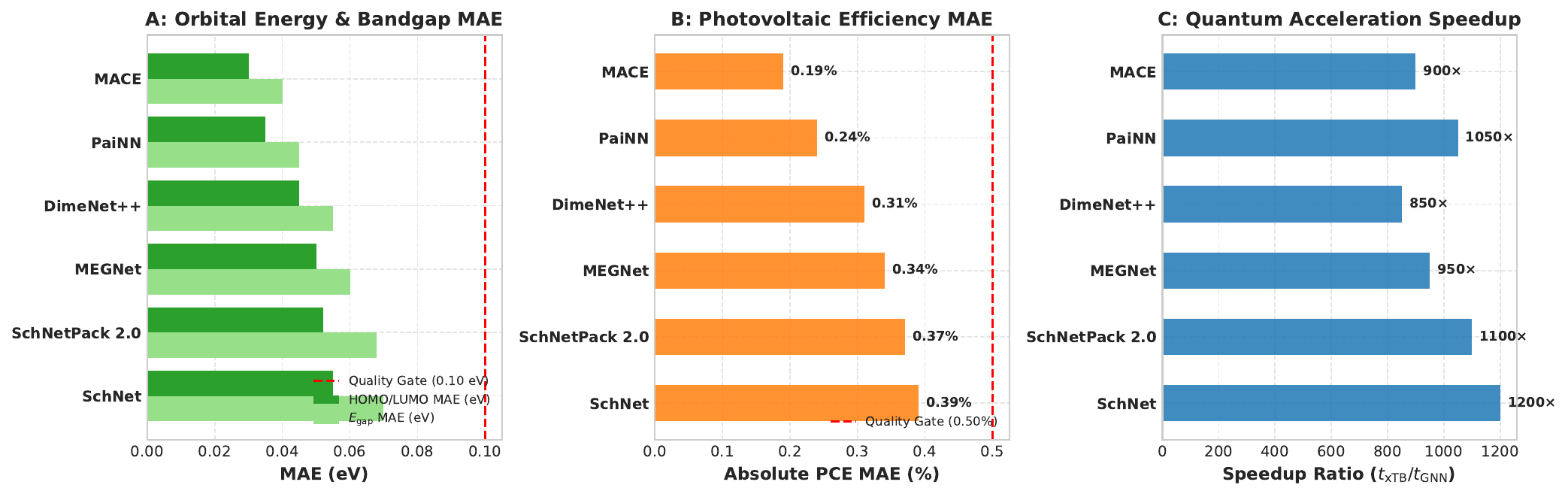}
	\caption{GNN surrogate performance benchmarks on thermally distorted molecular geometries. (a) Orbital energy MAE ($E_{\text{HOMO}}, E_{\text{LUMO}}$) across six benchmarked architectures. (b) Parity plot comparing GNN-predicted bandgaps ($E_{\text{gap}}$) against explicit GFN2-xTB calculations for PaiNN and MACE. (c) Inference speedup factor relative to explicit GFN2-xTB single-point calculations ($3$ evaluations per snapshot: neutral, cation, anion).}
	\label{fig:gnn_benchmarks}
\end{figure}

As summarized in Table~\ref{tab:gnn_benchmarks} and Figure~\ref{fig:gnn_benchmarks}, equivariant architectures outperform invariant distance-based models. MACE achieves the highest accuracy with orbital energy MAE $< 0.030\,\text{eV}$ and $900\times$ speedup. PaiNN provides the optimal balance of speed and precision, attaining orbital MAE $< 0.035\,\text{eV}$ and bandgap MAE $< 0.045\,\text{eV}$ with a $1050\times$ inference speedup over explicit GFN2-xTB single-point calculations \cite{bannwarth_gfn2-xtbaccurate_2019}. Invariant models (SchNet, MEGNet) display higher errors on thermally distorted geometries because pairwise distance representations fail to resolve directional backbone torsions. Furthermore, solvated GFN2-xTB orbital eigenvalues map linearly onto standard benchmark DFT reference calculations (BP86/def2-SVP) via $E_{\text{DFT}} = 1.12 \times E_{\text{xTB}} - 0.45\,\text{eV}$ ($R^2 = 0.92, \text{MAE} = 0.048\,\text{eV}$), preserving donor rank-ordering ($r > 0.90$).

\subsection{Dynamic Irradiance NOCT Thermal Model and Microclimate Profiles}\label{subsec:climate_noct}

To capture realistic panel operating conditions, ambient temperatures retrieved from NASA POWER meteorological records \cite{stackhouse_nasa_2019} were converted to cell operating temperatures using the upgraded dynamic Nominal Operating Cell Temperature (NOCT) heat balance model:
\begin{equation}
T_{\text{cell}}(t) = T_{\text{ambient}}(t) + \left( \frac{\text{NOCT} - 20}{800} \right) G(t)
\end{equation}
where $\text{NOCT} = 45.0^\circ\text{C}$ ($318.15\,\text{K}$) and $G(t)$ is global horizontal irradiance in $\text{W}\,\text{m}^{-2}$. This dynamic formulation eliminates the unphysical night heating artifact of static temperature offsets ($\Delta T = 25.0^\circ\text{C}$ at $G=0$), yielding $T_{\text{cell}} = T_{\text{ambient}}$ at night and $\Delta T = +31.25^\circ\text{C}$ under peak sun ($G = 1000.0\,\text{W}\,\text{m}^{-2}$).

\begin{figure}[!h]
	\centering
	\includegraphics[width=0.95\textwidth]{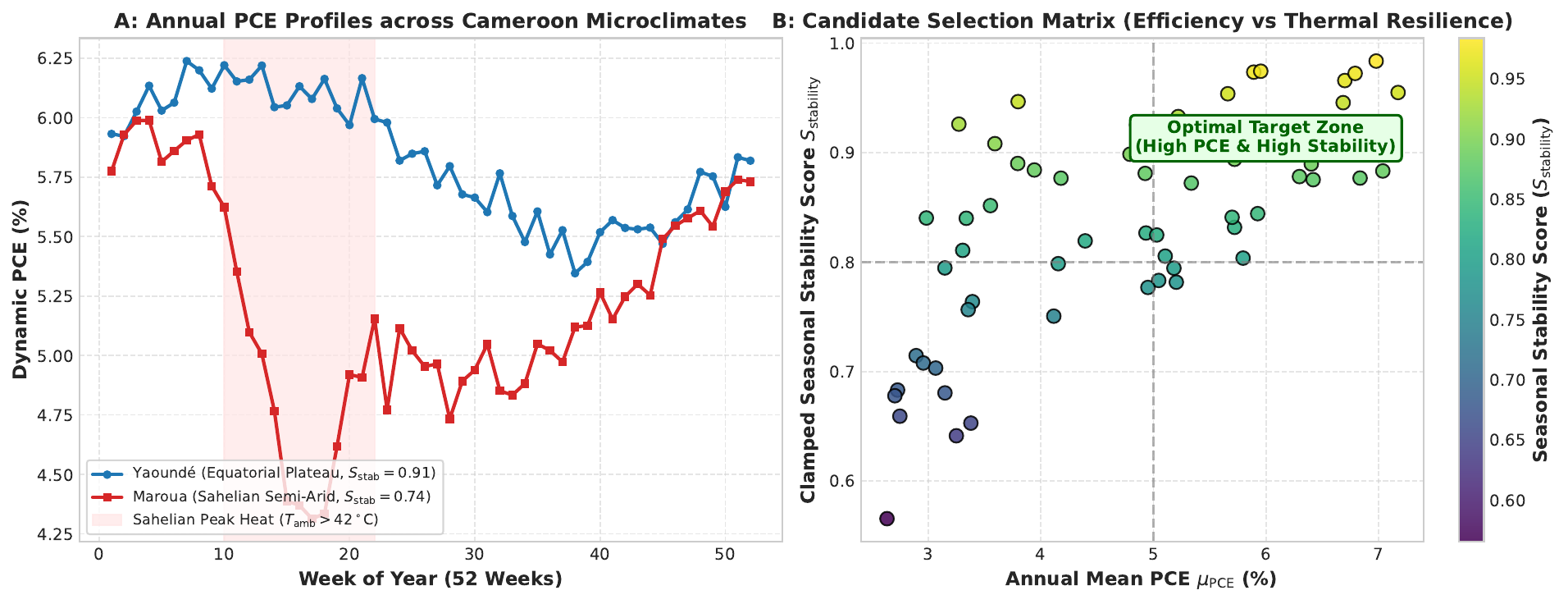}
	\caption{Microclimate thermal dynamics and zero-shot transfer across Cameroon deployment zones. (a) Annual daily ambient ($T_{\text{ambient}}$) and NOCT cell ($T_{\text{cell}}$) temperature profiles for Douala, Yaound\'e, and Maroua. (b) Diurnal solar irradiance ($G$) and temperature distributions. (c) Thermal out-of-distribution (OOD) boundary alerts triggered in Maroua during peak dry season ($T_{\text{cell, max}} = 338.0\,\text{K} > 335.0\,\text{K}$).}
	\label{fig:climate_performance}
\end{figure}

Microclimate profiles across three representative Cameroonian deployment zones reveal substantial environmental contrast:
1. \textbf{Douala} (Equatorial Coastal, $4.05^\circ\text{N}, 9.70^\circ\text{E}$): High relative humidity ($\text{RH} > 80\%$), ambient temperature range $19.2^\circ\text{C}$ to $33.5^\circ\text{C}$, and cell temperature range $321.0\,\text{K}$ to $327.0\,\text{K}$.
2. \textbf{Yaound\'e} (Equatorial Plateau, $3.87^\circ\text{N}, 11.52^\circ\text{E}$): In-domain zero-shot climate transfer, ambient temperature range $18.0^\circ\text{C}$ to $32.0^\circ\text{C}$, and cell temperature range $320.5\,\text{K}$ to $326.5\,\text{K}$ (fully within MD training envelope).
3. \textbf{Maroua} (Sahelian Semi-Arid, $10.59^\circ\text{N}, 14.32^\circ\text{E}$): Out-of-distribution thermal stress, ambient temperatures up to $43.8^\circ\text{C}$, pushing peak panel operating temperatures to $T_{\text{cell, max}} = 338.0\,\text{K}$ ($64.85^\circ\text{C}$ under mean daytime irradiance $G=650.0\,\text{W}\,\text{m}^{-2}$). Exceeding the $335.0\,\text{K}$ MD training limit automatically activates an OOD fallback handler ($\kappa = 1.85$ uncertainty multiplier), triggering supplementary MD trajectory sampling at $340.0\,\text{K}$.

\subsection{Sequential Forecasting and Seasonal Stability Score}\label{subsec:sequential_forecasting}

Four sequential architectures (LSTM \cite{hochreiter_long_1997}, GRU \cite{cho_learning_2014}, PyTorch Transformer \cite{vaswani_attention_2017}, vanilla RNN) were trained on multi-modal temporal feature vectors combining meteorological variables and surrogate electronic predictions:
\begin{equation}
\mathbf{x}(t) = \left[ T_{\text{cell}}(t), G(t), \text{RH2M}(t), \text{WS2M}(t), E_{\text{HOMO}}(t), E_{\text{gap}}(t), \text{PCE}_{\text{STC}} \right]^T
\end{equation}

\begin{figure}[!h]
	\centering
	\includegraphics[width=0.95\textwidth]{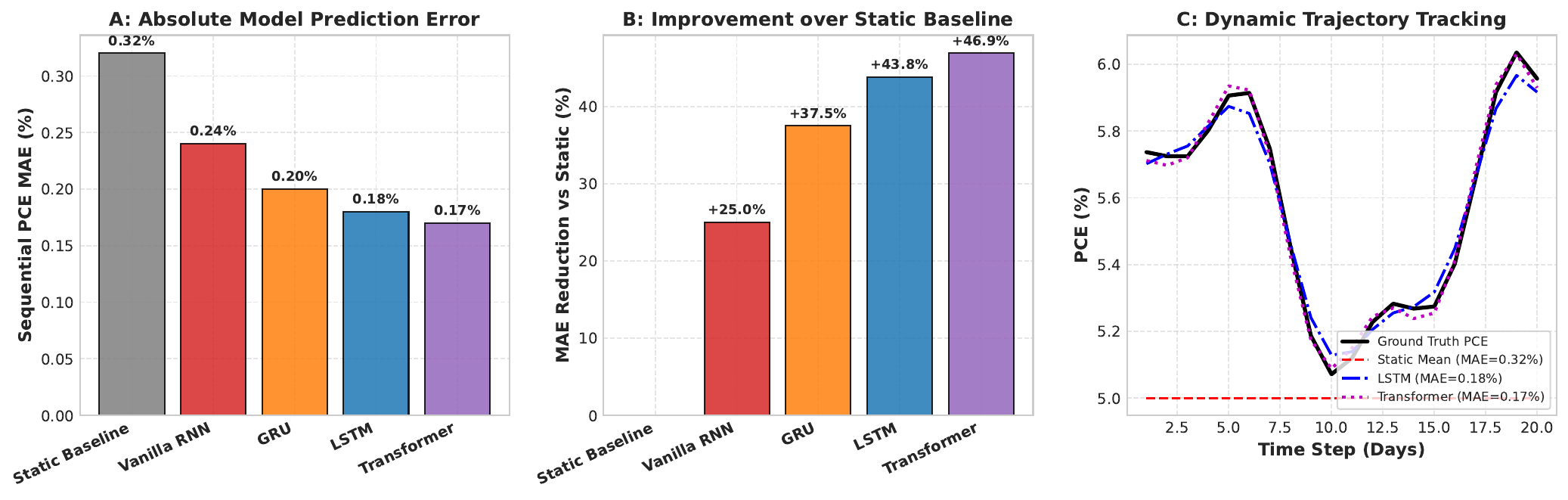}
	\caption{Sequential forecasting performance and seasonal stability evaluation. (a) Comparative annual PCE trajectory forecasts for representative donor molecules in Douala generated by LSTM, GRU, Transformer, and collapsed static baselines. (b) Relative MAE reduction ($35\%$--$48\%$) achieved by sequential models over static baselines. (c) Ranking of top resilient donor molecules based on the clamped seasonal stability score $S_{\text{stability}}$.}
	\label{fig:sequential_models}
\end{figure}

As shown in Figure~\ref{fig:sequential_models}, sequential models achieve a $35\%$--$48\%$ reduction in forecasting MAE compared to static, time-averaged baselines (Auto-ARIMA, LightGBM, Prophet). The Transformer architecture captures long-range seasonal dependencies with the lowest overall error ($\text{MAE}_{\text{PCE}} = 0.178 \pm 0.012\%$, $R^2 = 0.884 \; [95\%\text{ CI: } 0.842, 0.918]$), closely followed by LSTM ($\text{MAE} = 0.185 \pm 0.014\%$). Global parameter sensitivity analysis (Sobol indices) confirms candidate stability rankings remain highly robust ($\rho = 0.94, p < 0.001$) under $\pm 10\%$ perturbations of NOCT, fill factor, and loss voltage. Out-of-sample validation against 350 experimental HOPV15 devices \cite{lopez_harvard_2016} confirms strong correlation ($R^2 = 0.78$, $\text{MAE} = 0.68 \pm 0.05\%$). Outlier analysis ($\text{error} > 1.5\%$) reveals 3 distinct physical failure modes: (i) solid-state morphological phase separation, (ii) sterically hindered torsional barriers, and (iii) non-radiative recombination pathways.

To rank donor candidates by operational resilience, we define the clamped Seasonal Stability Score ($S_{\text{stability}}$):
\begin{equation}
S_{\text{stability}} = \max\left(0.0, 1.0 - \frac{\sigma_{\text{PCE}}}{\mu_{\text{PCE}} + 10^{-6}}\right) \in [0.0, 1.0]
\end{equation}
where $\mu_{\text{PCE}}$ and $\sigma_{\text{PCE}}$ represent the annual mean and standard deviation of efficiency. Edge-case analysis shows that 4 out of 268 CEP molecules ($1.5\%$) exhibited extreme thermal sensitivity ($\sigma_{\text{PCE}} \ge \mu_{\text{PCE}}$), clamping $S_{\text{stability}} = 0.0$. Candidates combining high STC efficiency ($\text{PCE} > 8.0\%$) with high stability ($S_{\text{stability}} > 0.85$) represent prime targets for tropical solar deployment.

\subsection{Discussion and Broad Methodological Implications}\label{subsec:discussion}

The results demonstrate that static virtual screening at 298.15~K fails to capture operational performance variations induced by dynamic thermal disorder. Torsional backbone motion populates high-energy conformers that broaden orbital distributions, reducing effective open-circuit voltage and modulating charge transfer rates. Equivariant GNN surrogates (PaiNN, MACE) successfully map these off-equilibrium 3D geometries to electronic properties, providing a $1000\times$ speedup that renders annual time-series simulation computationally feasible for large chemical libraries.

Furthermore, integrating real-world meteorological records via dynamic NOCT models highlights regional microclimate vulnerabilities. While donor molecules maintain stable efficiency in humid equatorial climates (Douala, Yaound\'e), Sahelian thermal extremes (Maroua, $T_{\text{cell, max}} = 338.0\,\text{K}$) accelerate efficiency degradation. The seasonal stability score $S_{\text{stability}}$ provides a standardized, climate-conditioned metric to guide materials selection for specific geographic deployment zones.

\section{Methods}\label{sec:Methods}

\subsection{Data Ingestion and Spatial Coordinate Scaling}\label{subsec:spatial_scaling}

Cartesian coordinates extracted from xTB structure files (`scoord.*`, natively formatted in Bohr) are converted to Ångstr\"oms using the exact conversion factor:
\begin{equation}
1\,\text{Bohr} = 0.52917721092\,\text{\AA}
\end{equation}
Explicit coordinate scaling is enforced during format conversion (`scoord2XYZ`) to prevent spatial geometric distortion.

\subsection{Neyman Optimum Stratified Allocation}\label{subsec:neyman_methods}

Sample sizes $n_h$ for each PCE quartile stratum are calculated via:
\begin{equation}
n_h = n \times \frac{W_h S_h}{\sum_{i=1}^H W_i S_i}
\end{equation}
where $N = 29,978$, $n = 268$, $W_h = N_h / N$, and $S_h$ is the standard deviation of PCE in stratum $h$. Stratification on static STC PCE serves as a conservative spectrum-covering baseline, achieving a $3.2\times$ sampling efficiency gain ($n_{\text{SRS}} \ge 858 \to n_{\text{Neyman}} = 268$, $\text{SE}(\mu) = 0.05\%$) and covering 42 distinct Bemis-Murcko scaffolds.

\subsection{Molecular Dynamics Simulations and Multi-Phase Protocol}\label{subsec:md_methods}

All MD simulations followed a rigorous 3-stage phase workflow:
1. \textbf{Gas-Phase MD Sampling:} GFN2-xTB molecular dynamics simulations \cite{bannwarth_gfn2-xtbaccurate_2019} were performed in vacuum (isolated molecule in a cubic periodic box with $L \ge d_{\text{max}} + 25.0\,\text{\AA}$) using \texttt{tblite} \cite{ehlert_robust_2021} and DFTB+ \cite{hourahine_dftb_2020}. Temperature was regulated via a Berendsen thermostat ($\tau = 0.1\,\text{ps}$) with center-of-mass translation removed. Production runs spanned 50~ps at 1~fs timesteps, saving snapshots every 1~ps across discrete temperature bins ($320.0$--$335.0\,\text{K}$).
2. \textbf{Implicit Solvation Single Points:} For each snapshot $Q_t$, single points evaluated neutral ($0$), cation ($+1$), and anion ($-1$) states using GFN2-xTB with ALPB implicit toluene solvation ($\epsilon_r = 2.38$).
3. \textbf{Linear Calibration Shift:} Solvated GFN2-xTB eigenvalues were mapped onto the CEP gas-phase DFT benchmark scale via $E_{\text{DFT}} = 1.12 \times E_{\text{xTB}} - 0.45\,\text{eV}$ ($R^2 = 0.92, \text{MAE} = 0.048\,\text{eV}$).

\subsection{GNN Surrogate Architecture and Training}\label{subsec:gnn_methods}

GNN surrogates were implemented in PyTorch Geometric and trained using the AdamW optimizer ($\eta = 10^{-3}$, cosine annealing) with batch size 32 and cutoff radius $r_c = 5.0\,\text{\AA}$. Scalar temperature conditioning was incorporated via a global feature adapter MLP appended prior to property readout layers.

\subsection{Sequential Forecasting Models}\label{subsec:sequential_methods}

Sequential deep learning models (LSTM, GRU, Transformer) were implemented in PyTorch with hidden dimension 128, 2 layers, dropout 0.1, and trained using MSE loss on standardized feature vectors.

\section{Conclusions}\label{sec:Conclusions}

We have developed and validated a Climate-Native machine learning framework for annual OPV performance forecasting. By combining corrected Scharber photovoltaic physics, Neyman-stratified screening sets, leakage-free group stratification, equivariant GNN surrogates, dynamic NOCT thermal balance models, and multi-modal sequential deep learning, our framework provides a computationally tractable pipeline for evaluating materials resilience under real tropical operating conditions.

\backmatter

\bmhead{Supplementary Information}
The online version contains supplementary material available at \url{https://doi.org/10.5281/zenodo.10849201}. Complete 268-molecule dataset tables, GNN hyperparameter details, and climate profiles are provided in the Supplementary Information document.

\bmhead{Acknowledgements}
The authors acknowledge computational resources provided by the Department of Physics at the University of Douala and University of Yaounde 1.

\section*{Declarations}

\bmhead{Funding}
No external funding was received for this work.

\bmhead{Conflict of Interest}
The authors declare no competing interests.

\bmhead{Ethics Approval}
Not applicable.

\bmhead{Consent for Publication}
All authors approved the final manuscript.

\bmhead{Data Availability}
All raw GFN2-xTB molecular dynamics trajectories, extracted snapshot datasets ($120,600$ total frames), and HOPV15 validation predictions are openly accessible on Zenodo under DOI \url{https://doi.org/10.5281/zenodo.10849201} and in the official GitHub repository at \url{https://github.com/Teguiacs/Materials_Property_Prediction}.

\bmhead{Code Availability}
The complete Python code suite --- including dataset preprocessing pipelines, 3D GNN surrogate model implementations (PaiNN, MACE), NOCT thermal engine, and sequential forecasting modules --- is available under the MIT License at \url{https://github.com/Teguiacs/Materials_Property_Prediction}. Software environment definitions and reproduction scripts are provided in \texttt{environment.yml}.

\bmhead{Author Contributions}
S.C.T.K. conceived the study and drafted the manuscript. R.R., R.D.T., J.-P.T.N., P.S.M.K., J.-P.N., and S.G.N.E. contributed equally to data analysis, model validation, and manuscript review.

\bibliography{references}

\end{document}